\documentclass[10pt,letterpaper,twocolumn]{article}

\PassOptionsToPackage{hyphens}{url}
\PassOptionsToPackage{usenames,dvipsnames}{xcolor}
\usepackage[10pt,nocopyright]{sty/sigmin}
\usepackage[square,comma,numbers,sort&compress]{natbib}
\usepackage{xcolor,url}
\usepackage[breaklinks,colorlinks]{hyperref}
\usepackage{epigraph}
\hypersetup{
  colorlinks,
  linkcolor={red!50!black},
  citecolor={blue!50!black},
  urlcolor={blue!50!black}
}
\usepackage{colortbl}
\usepackage{amsmath,amsopn,amssymb,amsthm}
\usepackage{endnotes,microtype,xspace,graphicx,fancyvrb,multirow}
\usepackage{booktabs}
\usepackage{pifont} 
\usepackage{array,underscore,relsize}
\usepackage{libertine}

\usepackage{fancyhdr}
\usepackage{enumitem}
\setlist[itemize]{nosep}
\usepackage{csquotes}
\usepackage[labelfont=bf,font=small]{caption}
\usepackage[belowskip=0pt,aboveskip=2pt]{subcaption}
\usepackage{balance}
\usepackage{stfloats}
\usepackage[normalem]{ulem}
\usepackage{tikz}
\usepackage{mathdots}
\usepackage{cancel}
\usepackage{color}
\usepackage{gensymb}
\usepackage{tabularx}
\usetikzlibrary{fadings}
\usepackage{calligra}
\usepackage{arydshln} 

\usepackage{fp}
\usepackage{siunitx}

\usepackage[normalem]{ulem}
\usepackage{tcolorbox}

\usepackage{multicol}
\usepackage{algorithm}
\usepackage[noend]{algpseudocode}

\makeatletter
\def\@dbflt#1{\@ifnextchar[{\@xdblfloat{#1}}{\@xdblfloat{#1}[t]}}
\makeatother

\newcommand{\sys}{\mbox{\textsc{Poppins}}\xspace}

\newcommand{\cc}[1]{\mbox{\smaller[0.5]\texttt{#1}}}

\fvset{fontsize=\scriptsize,xleftmargin=8pt,numbers=left,numbersep=5pt}

\InputIfFileExists{code/fmt.tex}{}{}

\def\Snospace~{\S{}}

\algnewcommand\algorithmicinput{\textbf{Input:}}
\algnewcommand\algorithmicoutput{\textbf{Output:}}
\algnewcommand\Input{\item[\algorithmicinput]}
\algnewcommand\Output{\item[\algorithmicoutput]}

\newif\ifdraft\drafttrue
\newif\ifnotes\notestrue
\ifdraft\else\notesfalse\fi

\ifdefined\pdfgentounicode
\input{glyphtounicode}
\fi

\newcolumntype{R}[1]{>{\raggedleft\let\newline\\\arraybackslash\hspace{0pt}}p{#1}}

\newcommand{\squishlist}{
\begin{itemize}[noitemsep,nolistsep]
  \setlength{\itemsep}{-0pt}
}
\newcommand{\squishend}{
  \end{itemize}
}

\usepackage{tikz}

\DeclareRobustCommand*{\startupstage}[1]{%
  \textcolor[gray]{0.15}{\ding{\numexpr191+#1\relax}}}

\usepackage{xstring}
\newcommand{\PP}[1]{%
  \noindent{\bfseries
    \noexpandarg\IfEndWith{#1}{.}{#1}{#1.}}%
  \@\space\ignorespaces%
}

\DeclareRobustCommand{\halfcheck}{\ding{51}\kern-1.2ex\raisebox{1ex}{\rotatebox[origin=c]{125}{\textbf{--}}}}

\newcommand{\B}{\,\text{B}\xspace}
\newcommand{\K}{\,\text{K}\xspace}

\newcommand{\GB}{\,\text{GB}\xspace}
\newcommand{\TB}{\,\text{TB}\xspace}

\newcommand{\GBs}{\,\text{GB/s}\xspace}

\newcommand{\etal}{\textit{et al}.\xspace}

\newcommand{\eg}{\textit{e}.\textit{g}.}

\newcommand{\boxbeg}{
\noindent\begin{tabular}{|l|}\hline
\begin{minipage}{3.2in}
\noindent
}

\newcommand{\boxend}{
\end{minipage}\\ \hline
\end{tabular}
}

\makeatletter
\DeclareRobustCommand{\todo}{\@ifnextchar\bgroup{\@todoarg}{\textcolor{red}{\textbf{[TODO]}}\xspace}}
\newcommand{\@todoarg}[1]{\textcolor{red}{\textbf{[TODO: #1]}}}
\makeatother

\begin{document}

\title{\sys: Why Move So Many Bytes? Accelerating Serverless LLM Cold Starts with Lossless Compression}
\author{%
{\fontsize{11pt}{14pt}\selectfont
Tiancheng Hu$^{1,2}$ \quad
Zijing Xu$^{3}$ \quad
Yilong Luo$^{1,2}$ \quad
Jin Qin$^{4,5}$ \quad
Shijiao Yu$^{6}$ \quad
Junhao Hu$^{1,2}$}\\[3pt]
{\fontsize{11pt}{14pt}\selectfont
Yuzheng Wang$^{1,2}$ \quad
Xiangyun Deng$^{1,2}$ \quad
Yang Liu$^{7}$ \quad
Zhongzhe Hu$^{8}$ \quad
Tao Xie$^{1,2,9}$\thanks{Corresponding author.}}\\[7pt]
{\fontsize{9.5pt}{12.5pt}\selectfont
$^{1}$Peking University \quad
$^{2}$Beijing Tongming Lake Information Technology Application Innovation Center}\\[1.5pt]
{\fontsize{9.5pt}{12.5pt}\selectfont
$^{3}$Tsinghua University \quad
$^{4}$Institute of Computing Technology, Chinese Academy of Sciences}\\[1.5pt]
{\fontsize{9.5pt}{12.5pt}\selectfont
$^{5}$University of Chinese Academy of Sciences \quad
$^{6}$Huazhong University of Science and Technology}\\[1.5pt]
{\fontsize{9.5pt}{12.5pt}\selectfont
$^{7}$Shanghai Jiao Tong University \quad
$^{8}$Huawei Technologies Company Ltd. \quad
$^{9}$Fudan University}%
}
\date{}
\maketitle

\sloppy

\begin{abstract}
Serverless LLM serving has become a popular, cost-efficient cloud paradigm in recent years.
However, growing model sizes make cold starts increasingly slow due to a prolonged weight-loading phase capped by physical I/O bandwidths.
We observe that LLM weights achieve substantial size reduction under modern lossless compression, while high-throughput GPU decompression turns fewer transferred bytes directly into faster weight loading.
Based on this insight, we present \sys, the first serverless LLM serving system built around lossless compression.
To adapt lossless compression to multiple loading tiers, \sys introduces a page-aligned split-plane checkpoint format and multi-tier loading pipeline that keep checkpoints compressed across storage, host memory, and RDMA paths and reconstruct native weights in HBM, accelerating cold starts by $1.59\times$ on average over serverless baselines (up to $42.7\times$ over vLLM).
At the cluster scale, \sys further co-designs a fast model switcher for rapid model switching with a comprehensive model loading scheduler that selects the optimal target GPUs and loading path for instance deployment.
Under production traces, \sys improves SLO attainment by up to $5.05\times$ and cluster throughput by up to $3.79\times$ over state-of-the-art serverless LLM systems.
\end{abstract}
\section{Introduction}
\label{s:intro}

As large language models (LLMs) advance in capabilities, their rapidly growing parameter scales continue to inflate checkpoint sizes and make model cold starts increasingly slow.
Fast model startup is critical across modern GPU clusters, from failure recovery in large-scale training~\cite{wang2023gemini,jiang2024megascale} to elastic instance scaling~\cite{zhang2025blitzscale}.
This need is more acute in serverless LLM serving~\cite{fu2024serverlessllm,yu2025torpor,xiang2025aegaeon,yu2026prism,zhou2026janus}: as larger models drive up serving costs, cloud platforms increasingly adopt the cost-efficient serverless paradigm~\cite{shahrad2020serverless,wang2021faasnet,xiang2026servegen} to launch and switch models on demand rather than dedicating idle GPUs to every model.
Because these cold starts sit directly on the critical path, accelerating them is essential for meeting latency service-level objectives (SLOs) at low cost for model serving.

\begin{figure*}[!t]
\centering
\includegraphics[width=0.9\textwidth]{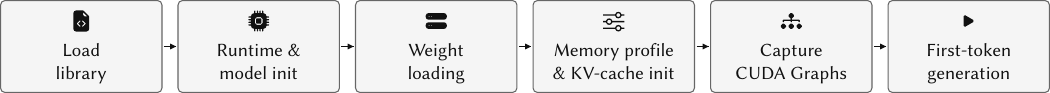}
\caption{The cold-start workflow of a serverless LLM worker.}
\label{fig:mot-lifecycle}
\end{figure*}

Cold-starting an LLM instance includes initializing the serving runtime, loading model weights into GPU memory, and preparing execution states (\eg, KV caches and CUDA Graphs) before generating the first token (\autoref{fig:mot-lifecycle}).
Existing works seek to shorten this critical path along two directions: accelerating the weight-loading data path by exploiting faster memory tiers and aggregated link bandwidth~\cite{fu2024serverlessllm,yu2025torpor,zhang2025blitzscale,yu2026faascale,yu2026prism}, and reducing non-loading control-path overheads via prewarmed workers and state materialization~\cite{lou2026warmserve,zeng2025medusa,lou2026hydraserve,kim2026cairn,zhou2026janus}.
However, once control-path overheads are largely eliminated, model weight loading becomes the predominant bottleneck, which is capped by physical I/O bandwidths (\autoref{s:bg-bottleneck}). 

\PP{Key insight}
Our key insight is that \emph{lossless compression} can break this physical I/O bandwidth wall.
First, we observe that floating-point weights in LLMs (\eg, BF16) exhibit highly concentrated exponent distributions that are well suited to entropy compression~\cite{meta-dietgpu}, shrinking model checkpoint size and substantially reducing the bytes transferred (\autoref{s:bg-compression}).
Second, lossless compression aligns naturally with the serverless workflow: modern GPUs can achieve decompression throughput of hundreds to over a thousand \GBs, orders of magnitude faster than physical I/O bandwidth, translating byte reduction directly into faster weight loading. Moreover, read-only checkpoints can be compressed once without online compression overhead and cached in compressed form to pack more models into limited host DRAM (\autoref{s:mot-opp}).

\PP{\sys}
However, turning lossless compression benefits into end-to-end serverless LLM serving gains is far from straightforward: existing serverless stacks are built around direct DMA transfers of fixed-layout raw tensors, whereas lossless compression introduces variable-length data that can stall I/O pipelines and erase the transfer-time savings.

To bridge this gap, we present \sys, the first serverless LLM serving system built around lossless compression.
At its core, \sys keeps model checkpoints compressed across multiple weight-loading tiers and reconstructs them into native model weights in HBM, a capability missing in existing systems yet critical for breaking physical I/O limits.
\sys further co-designs model switching with cluster-wide scheduling to select optimal target GPUs and multi-tier loading paths so serving instances cold-start and switch rapidly to meet latency SLOs.

The design of \sys addresses two key challenges:

\emph{Challenge 1: How to efficiently load compressed model weights across multiple tiers?}
Lossless compression splits each floating-point weight into its exponent and remaining bits, compressing only the exponents into variable-length data while leaving the remaining bits unchanged.
Directly applying compression in existing checkpoint formats~\cite{safetensors,fu2024serverlessllm} breaks direct tensor indexing and page-aligned GPUDirect Storage (GDS) reads~\cite{nvidia-gds}.

\sys addresses this challenge by introducing a page-aligned split-plane checkpoint format that stores compressed exponents and remaining bits separately.
On the storage I/O path, \sys pipelines dual-plane GDS reads with GPU decompression and native weight reconstruction to saturate storage I/O bandwidth.
Furthermore, \sys optimizes the host-DRAM and cross-server RDMA paths through compressed DRAM caching, layer-pipelined loading, and multi-GPU bandwidth aggregation (\autoref{s:design-ssd}). 

\emph{Challenge 2: How to translate lossless compression into cluster-scale serverless serving gains?}
Accelerating weight loading alone does not directly translate into cluster-level gains, where limited GPU HBM capacity forces GPUs to frequently switch models via Virtual Memory Management (VMM).
During a model switch, waiting for outgoing requests to finish stalls the weight transition, yet overlapping compressed loading with active execution is hindered by scarce freed memory and dynamic VMM remapping that invalidates pinned GPUDirect registrations.
Across the cluster, compression also alters per-node cache residency and transfer costs across pre-compressed and uncompressed tiers, coupling placement with available link bandwidth and GPU states beyond what simple locality heuristics can capture.

\sys addresses this challenge by co-designing per-GPU model switching with cluster-wide model loading scheduling.
On each GPU, \sys opportunistically maps reclaimed KV cache pages to partial virtual weight slices to preload more compressed weights during ongoing execution, while decoupling static GPUDirect I/O buffers from the elastic VMM pool to avoid re-registration (\autoref{s:design-switch}).
At the cluster level, \sys constructs a comprehensive analytical latency model over checkpoint cache residency, available link bandwidth, and GPU runtime states to select the target GPUs and loading path with minimum startup latency (\autoref{s:design-sched}).

In addition, \sys extends lossless compression across diverse floating-point formats used in both full-precision and quantized LLM serving, including BF16, FP16, FP32, and low-precision quantized FP8.
This broad compatibility enables \sys to accelerate both native and quantized model deployments.

\PP{Results}
We implement \sys atop vLLM~\cite{kwon2023vllm} and evaluate it comprehensively with \textbf{two production traces and 34 representative LLMs of varying architectures and sizes on a 40-H100 cluster}.
For model cold-start latency, \sys outperforms state-of-the-art serverless baselines across the storage, host-DRAM, and RDMA paths by $1.73\times$, $1.65\times$, and $1.39\times$ on average, respectively, and accelerates vLLM by up to $42.7\times$.
In end-to-end serverless LLM serving, \sys improves TTFT SLO attainment, TPOT SLO attainment, and total cluster throughput by up to $3.41\times$, $5.05\times$, and $3.79\times$ over existing serverless baselines, respectively.

In summary, we make the following contributions:
\squishlist
\item Characterizing the cold-start bottleneck and the opportunity of lossless compression for serverless LLM.
\item Designing a loading-optimized compressed checkpoint format and optimizing multi-tier I/O paths across storage, host memory, and RDMA to effectively reduce model weight-loading time.
\item Building \sys, a complete serverless LLM serving system with lossless compression, and evaluating it on a 40-H100 cluster under production traces.
\squishend

\section{Background and Motivation}
\label{sec:bg&mot}

\subsection{Cold Start of Serverless LLM Serving}
\label{s:bg-bottleneck}

\begin{figure}[!htb]
\centering
\includegraphics[width=0.9\columnwidth]{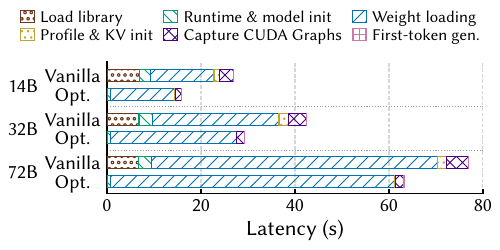}
\caption{Latency breakdown of cold start. Measured across Qwen2.5 (14B, 32B, and 72B) in vLLM~\cite{kwon2023vllm} cold start from a local SSD checkpoint striped across four NVMe drives. \emph{Vanilla} runs stock vLLM, while \emph{Opt.} reuses a prewarmed worker with a precomputed KV-cache budget and offline-captured CUDA Graphs~\cite{zeng2025medusa}.}
\label{fig:mot-bottleneck}
\end{figure}
\PP{Cold-start workflow}
\autoref{fig:mot-lifecycle} decomposes a complete serverless LLM cold start from a local checkpoint, which contains six stages~\cite{fu2024serverlessllm,zeng2025medusa,lou2026hydraserve}. \startupstage{1} Library loading. A GPU worker starts from a Python process and imports serving code and runtime libraries (\eg, PyTorch)~\cite{oakes2018sock,du2020catalyzer,wang2021faasnet}. \startupstage{2} Runtime and model initialization. After that, the worker initializes the CUDA context and distributed communicators, loads the tokenizer, and instantiates layers, operators, and unpopulated GPU parameter tensors from the model configuration~\cite{hong2024optimus,zeng2025medusa}.
\startupstage{3} Weight loading. Next, the model loader reads serialized checkpoint shards from storage, resolves tensor bindings, and populates the corresponding HBM parameter tensors for inference~\cite{bai2020pipeswitch,fu2024serverlessllm}.
\startupstage{4} Memory profiling and KV-cache initialization. Once weights are loaded, the worker runs a dummy forward pass to measure peak activation memory and allocates KV-cache blocks in the remaining GPU memory~\cite{kwon2023vllm,zeng2025medusa}.
\startupstage{5} CUDA Graph capture. Subsequently, to accelerate model forwarding during serving, the worker runs warm-up and capture forwards across the target batch sizes into CUDA Graphs for replay~\cite{kwon2023vllm,zeng2025medusa}.
\startupstage{6} First-token generation. Finally, the worker prefills the incoming prompt to generate the first output token~\cite{patel2024splitwise,zhong2024distserve}.

\PP{Weight loading on the critical path}
Prior serverless systems eliminate library loading and runtime initialization overhead by maintaining pre-warmed worker pools with initialized CUDA contexts and communication runtimes~\cite{bai2020pipeswitch,yu2025torpor,zhang2025blitzscale,lou2026warmserve,yu2026prism} or restoring GPU process checkpoints~\cite{wei2025phoenixos}. Furthermore, recent systems reduce KV-cache initialization and graph-capture overhead by profiling KV budgets and capturing CUDA Graphs offline~\cite{zeng2025medusa}.
However, while these techniques largely eliminate the other startup stages, weight loading remains bounded by physical I/O bandwidth and becomes the dominant cold-start bottleneck.

As shown in \autoref{fig:mot-bottleneck}, weight loading dominates cold-start latency across different model sizes even with high-concurrency disk reads.
In the vanilla vLLM, weight loading already accounts for $50\%$--$79\%$ of cold-start latency across the 14B--72B models, because checkpoint size scales proportionally.
In the optimized version, reusing a prewarmed worker with offline KV and CUDA Graph materialization further pushes weight loading to $96\%$ of cold-start end-to-end latency.
Although prior systems adopt layer-wise pipelining to mask model-loading latency~\cite{bai2020pipeswitch,yu2025torpor,zhang2025blitzscale,yu2026faascale}, prefill computation takes only tens to hundreds of milliseconds whereas weight loading spans several to tens of seconds, leaving little opportunity for computation to overlap and yielding limited end-to-end gain.
Similarly, caching checkpoints in pinned host DRAM~\cite{fu2024serverlessllm} or scaling out active models over cross-node RDMA~\cite{zhang2025blitzscale} remains constrained by PCIe and network I/O bandwidths, requiring direct acceleration of the weight-loading path.

\subsection{Lossless Floating-Point Compression}
\label{s:bg-compression}

\begin{figure}[!t]
\centering
\includegraphics[width=0.9\columnwidth]{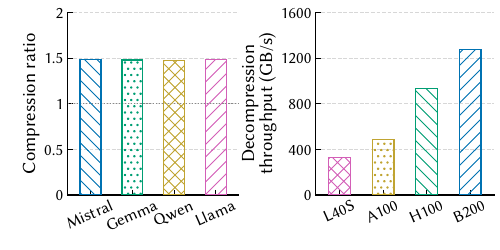}
\caption{(a)~Lossless compression ratios across mainstream BF16 LLM families. (b)~GPU decompression throughput on diverse GPUs.}
\label{fig:bg-codec-ratios}
\end{figure}

\PP{Floating-point statistical structure and compression principle}
Floating-point formats are the dominant representation for LLM parameters, motivating recent work to exploit their bit-level distributions for lossless compression~\cite{hershcovitch2025zipnn,hao2024neuzip,zhang2025dfloat11,tan2026shannon,fan2026zipserv}.
In BF16~\cite{kalamkar2019bfloat16,micikevicius2018mixed}, one of the most widely used formats in LLMs, each 16-bit weight consists of 1 sign bit, 8 exponent bits, and 7 fraction bits.
In LLM weights, sign and fraction bits are nearly uniform (about $7.9\,$bits of entropy) and incompressible, whereas the 8-bit exponent concentrates into a narrow range with only $2.7\,$bits of entropy~\cite{tan2026shannon,fan2026zipserv}.
Because the 8-bit exponent straddles both bytes of a 16-bit BF16 word, applying byte-level range Asymmetric Numeral Systems (rANS) entropy compression~\cite{meta-dietgpu,ma2026ucclzip} directly mixes low-entropy exponent bits with high-entropy sign and fraction bits, yielding only $1.22\times$ compression ($18\%$ reduction).
Isolating the exponent bits into a dedicated byte plane for rANS compression while keeping the sign and fraction bits unchanged instead shrinks exponents by about $3\times$, consistently achieving $1.48\times$ lossless compression across BF16 checkpoints from mainstream LLM families~\cite{mistral, gemma, qwen, llama} (\hyperref[fig:bg-codec-ratios]{Figure~\ref*{fig:bg-codec-ratios}(a)}).

\begin{figure}[!t]
\centering
\includegraphics[width=0.9\columnwidth]{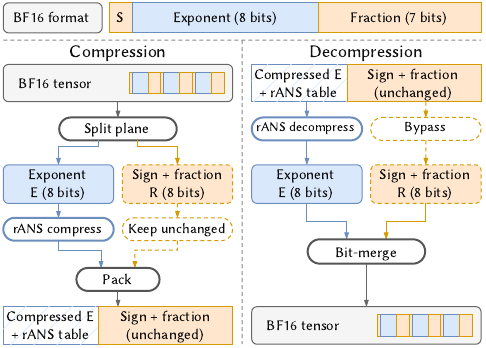}
\caption{Split-plane BF16 ANS compression workflow.}
\label{fig:bg-codec-planes}
\end{figure}

\PP{GPU compression algorithm}
Existing works leverage GPUs to accelerate lossless compression and decompression~\cite{meta-dietgpu,hao2024neuzip,zhang2025dfloat11,fan2026zipserv,ma2026ucclzip}.
\autoref{fig:bg-codec-planes} illustrates the workflow of a representative split-plane codec, DietGPU~\cite{meta-dietgpu}.
During compression (\autoref{fig:bg-codec-planes}, left), the GPU splits each BF16 tensor into an 8-bit exponent plane $E$ and an 8-bit sign-and-fraction plane $R$, compresses $E$ with rANS while keeping $R$ unchanged, and packs the compressed exponents and rANS table with the unchanged $R$ plane.
During decompression (\autoref{fig:bg-codec-planes}, right), the GPU decodes the compressed exponents to recover $E$ while $R$ bypasses decompression, and then bit-merges $(E, R)$ to restore the native tensor.

\subsection{Accelerating Weight Loading with Compression}
\label{s:mot-opp}

Based on the observations of the weight-loading bottleneck in serverless cold starts (\autoref{s:bg-bottleneck}) and the substantial size reduction of floating-point compression (\autoref{s:bg-compression}), applying lossless compression to LLM weight loading offers clear benefits.

First, given the wide gap between GPU decompression throughput and physical I/O bandwidths, transferring fewer bytes and decompressing on the target GPU can substantially reduce weight-loading latency.
As shown in \hyperref[fig:bg-codec-ratios]{Figure~\ref*{fig:bg-codec-ratios}(b)}, GPU rANS decompression sustains hundreds to over a thousand \GBs across modern GPUs, far exceeding typical I/O link bandwidths (\eg, multi-SSD, PCIe, and RDMA link bandwidths).
Because GPU decompression is one to two orders of magnitude faster than I/O transfer, its runtime overhead is negligible compared to the transfer time saved by shrinking checkpoint size.

Second, serverless serving naturally avoids online compression overhead because models are registered ahead of serving and their weights remain read-only across repeated cold starts and instance scaling.
Moreover, keeping checkpoints compressed packs more models into limited pinned DRAM caches, improving cache hit rates under multi-model serving and reducing fallbacks to slower disk reads.

\section{Design Overview}
\label{s:design}
\label{s:design-overview}

\begin{figure}[!t]
\centering
\includegraphics[width=0.8\columnwidth]{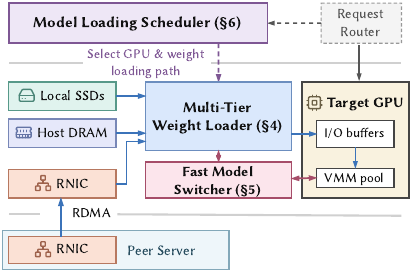}
\caption{Architecture overview of \sys.}
\label{fig:design-arch}
\end{figure}

\autoref{fig:design-arch} presents the architecture of \sys, which consists of three key components across the cluster and individual GPU servers to turn lossless compression into end-to-end cold-start speedups and cluster-level serving benefits.

On each server, the \emph{Multi-Tier Weight Loader} supports weight loading from local SSDs, pinned host DRAM, and peer servers over RDMA around a unified split-plane compressed checkpoint format with GPU direct I/O transfer (\autoref{s:design-ssd}).
Meanwhile, the \emph{Fast Model Switcher} accelerates model switching on the target GPU by opportunistically preloading compressed weights (\autoref{s:design-switch}).
Across the cluster, the \emph{Model Loading Scheduler} manages quota-aware FIFO scheduling and tracks checkpoint cache residency, available link bandwidth, and GPU runtime states to jointly select the optimal target GPUs and weight-loading paths (\autoref{s:design-sched}).

\PP{End-to-end workflow}
User requests first arrive at the \emph{Request Router}, which dispatches them directly to an active instance when capacity permits, or otherwise triggers the \emph{Model Loading Scheduler} to launch a new instance.
Next, the scheduler selects the target GPUs and the optimal loading path, after which the \emph{Multi-Tier Weight Loader} loads and reconstructs the compressed checkpoint into HBM, coordinating with the \emph{Fast Model Switcher} to preload weights if the target GPUs are switching from another running model.
Finally, once the instance is ready, the router forwards the pending requests to serve inference.

\section{Multi-Tier Weight Loader}
\label{s:design-ssd}

The \emph{Multi-Tier Weight Loader} accelerates weight loading across storage, host memory, and cross-server networks with lossless compression.
To achieve this, we first design a unified split-plane checkpoint format (\autoref{s:design-ckpt}), and then build tailored loading pipelines atop this format for direct SSD-to-GPU loading (\autoref{s:design-ssd-path}), host-DRAM caching and fast wakeup (\autoref{s:design-dram-path}), and cross-server RDMA fetching (\autoref{s:design-rdma}).

\subsection{Split-Plane Checkpoint Format}
\label{s:design-ckpt}

\begin{figure}[!t]
\centering
\includegraphics[width=0.9\columnwidth]{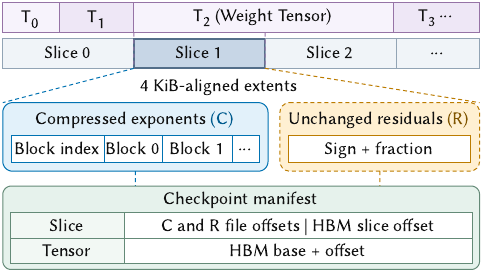}
\caption{Split-plane checkpoint format.}
\label{fig:design-ckpt}
\end{figure}

Existing checkpoint formats cannot directly support high-throughput compressed weight loading into GPUs.
Standard formats (\eg, Safetensors~\cite{safetensors}) store a file-front JSON header and load weights tensor-by-tensor, while loading-optimized formats (\eg, ServerlessLLM~\cite{fu2024serverlessllm}) linearize raw tensors into contiguous binary partitions so they can be bulk-loaded directly into a contiguous HBM weight buffer with \cc{base+offset} tensor addressing.
Applying split-plane compression breaks this direct file-to-buffer layout, as reconstructing each weight region requires both variable-length compressed exponents ($C$) and unchanged residuals ($R$).

\autoref{fig:design-ckpt} illustrates \sys's split-plane checkpoint format, which reconciles page-aligned plane separation with efficient GPU decompression parallelism.
\sys partitions each checkpoint's linearized native weight layout into fixed-size slices, physically segregating every slice into two separate $4\,$KiB-aligned file extents: a contiguous unchanged residual extent $R$, and a compressed exponent extent $C$ that packs fine-grained variable-length rANS blocks behind an internal block offset index list with outer $4\,$KiB padding while feeding parallel GPU decompression in one sequential read (partitioning details in \autoref{s:impl}).

To avoid extra tensor copies after decompression, \sys allocates a single contiguous virtual HBM weight buffer and maps all model parameters onto it as \cc{base+offset} tensor views.
A standalone checkpoint manifest records both each slice's file offsets and target buffer offset and each tensor's \cc{base+offset} range, so that reconstructing a slice into its target region places weights directly at the final virtual addresses of the corresponding weight tensors.
This loading-optimized contiguous allocation model is adopted by prior systems~\cite{fu2024serverlessllm,zhang2025blitzscale,yu2025torpor} and integrates cleanly into production serving frameworks (\eg, vLLM~\cite{kwon2023vllm}).

\subsection{Direct SSD-to-GPU Loading}
\label{s:design-ssd-path}

Atop this split-plane format and contiguous HBM weight buffer, \sys loads compressed checkpoints from local SSDs directly into GPUs via GDS.
Because the target weight buffer already reserves the full uncompressed model footprint, staging the compressed checkpoint in a separate HBM buffer for out-of-place reconstruction would inflate peak GPU memory and risk out-of-memory failures.
Conversely, registering the entire tens-of-gigabyte target weight buffer with GDS (\cc{cuFileBufRegister}~\cite{nvidia-gds}) to read directly into it incurs hundreds of milliseconds of memory registration latency~\cite{nvidia-bar1,yan2025phoenix}, whereas skipping registration falls back to \cc{cuFile}'s internal bounce-buffer path and severely degrades storage I/O bandwidth.
To avoid both memory bloat and registration overhead, \sys pre-registers only a small pool of reusable staging buffers and pipelines GDS reads, GPU decompression, and in-place reconstruction slice by slice into the target weight buffer.

\PP{Dual-plane pipeline}
Within each slice, $C$ and $R$ differ substantially in byte size, and $C$ must undergo GPU decompression into $E$ before bit-merging, so the two planes become ready at different rates.
If one plane waited for its counterpart inside the small pre-registered staging pool before merging, stalled slots would quickly block subsequent GDS reads and underutilize storage I/O bandwidth.
\sys instead decouples storage I/O into a dual-plane pipeline with dedicated worker pools sized to each plane's workload, landing both planes directly into the target HBM slice.
Specifically, residual workers copy $R$ directly into the upper half of the target slice, while exponent workers read compact $C$ extents into a small staging buffer and decompress $C \rightarrow E$ into the lower half independently, synchronizing only right before bit-merging. Moreover, because target slices occupy disjoint regions in the HBM weight buffer, concurrent $C$ and $R$ reads across SSDs can populate their respective half-slices and free staging slots out of order.
Bit-merging then launches for each slice as soon as both halves arrive without waiting on earlier slices, keeping storage I/O bandwidth saturated (\autoref{s:eval-breakdown}).

\PP{Zero-buffer in-place bit-merge}
Once both halves of a target slice arrive, decompressed exponents $E$ and unchanged residuals $R$ already occupy the lower and upper halves of the destination HBM slice itself.
Merging $[E \mid R]$ via extra HBM scratch buffers is undesirable: sharing scratch buffers across slices incurs extra HBM copy-backs and serializes concurrent reconstructions.
This problem is especially acute in scenarios such as opportunistic weight preloading during model switching, where hundreds of preloaded slices must be reconstructed simultaneously (explained later in \autoref{s:design-switch}).
\sys therefore reconstructs model weights strictly in place with zero extra HBM buffers.

However, performing this merge in place on a GPU faces two challenges: writing each 2-byte weight $(E_i, R_i)$ directly to its final offset $2i$ would overwrite unread exponents (\eg, $E_{2i}$) needed by other concurrent thread blocks, whereas chasing element-wise in-place cycles causes scattered 1--2 byte HBM accesses that severely waste memory bandwidth.
\autoref{alg:bitmerge} resolves both challenges by viewing each slice as $2m$ shared-memory-sized tiles and separating byte-level merging from tile-level reordering into two passes.
In Pass~1 (\hyperref[line:bm-p1-s]{lines~\ref*{line:bm-p1-s}--\ref*{line:bm-p1-e}}), each thread block pairs one exponent tile $E_k$ ($T[k]$) with its matching residual tile $R_k$ ($T[m+k]$) in shared memory, merges them into two BF16 weight tiles, and writes them back to the exact same slots $T[k]$ and $T[m+k]$, so concurrent blocks access strictly disjoint memory.
In Pass~2 (\hyperref[line:bm-p2-s]{lines~\ref*{line:bm-p2-s}--\ref*{line:bm-p2-e}}), moving these merged tiles to their final model-order slots ($\pi(k)=2k$, $\pi(m+k)=2k+1$) decomposes into short, disjoint tile-level cycles: each thread block handles one cycle by rotating whole tiles through shared memory, ensuring fully coalesced HBM accesses without cross-block synchronization.

\begin{algorithm}[!t]
\caption{Zero-buffer In-Place Tiled Bit-Merge}
\label{alg:bitmerge}
\small
\begin{algorithmic}[1]
\Input Exponents $E$ and residuals $R$ in adjacent halves of one HBM slice $[E\mid R]$
\Output Native BF16 model weights in the same slice
\State View $[E\mid R]$ as $2m$ tiles $T[0..2m)$ of $B$ bytes each.
\Statex \hspace{\algorithmicindent}$E_k$ occupies $T[k]$ and $R_k$ occupies $T[m+k]$.
\Statex \textcolor{ForestGreen!65!black}{\textit{Pass 1. Merge each pair in its original slots.}}
\For{$k=0,\ldots,m-1$ \textbf{in parallel}}\label{line:bm-p1-s}
  \State Copy exponent tile $E_k$ into one shared tile $S$.
  \State $E_k \gets \mathrm{Merge}(S_{\rm lo}, (R_k)_{\rm lo})$
  \State $S_{\rm lo} \gets (R_k)_{\rm hi}$
  \State $R_k \gets \mathrm{Merge}(S_{\rm hi}, S_{\rm lo})$\label{line:bm-p1-e}
\EndFor
\Statex \textcolor{ForestGreen!65!black}{\textit{Pass 2. Put the merged tiles in model order.}}
\State $\pi(k)\gets 2k,\quad \pi(m+k)\gets 2k+1$ for $0\le k<m$.
\For{each cycle of misplaced tiles \textbf{in parallel}}\label{line:bm-p2-s}
  \State Choose a starting slot $s$ and save $S\gets T[s]$.
  \For{each other slot $k$, walking backwards from $s$}
    \State $T[\pi(k)]\gets T[k]$
  \EndFor
  \State $T[\pi(s)]\gets S$\label{line:bm-p2-e}
\EndFor
\end{algorithmic}
\end{algorithm}

\subsection{DRAM Caching and Fast Wakeup}
\label{s:design-dram-path}

While direct SSD loading accelerates initial cold starts, serverless workloads repeatedly reactivate models across bursts, making host DRAM essential for subsequent launches~\cite{fu2024serverlessllm,yu2025torpor,yu2026prism,zhou2026janus}.
\sys's DRAM path complements SSD loading by asynchronously caching compressed checkpoints into host memory, pipelining H2D restoration with layer execution, and aggregating multi-GPU bandwidth for fast wakeup.

\PP{Asynchronous compressed DRAM caching}
Because GDS transfers checkpoints directly from SSDs into GPU HBM, host DRAM holds no copy of the checkpoint initially.
Rather than re-reading the checkpoint from SSDs, as compressed $(C, R)$ extents stream through the GPU staging buffers during loading, \sys asynchronously copies them via device-to-host (D2H) transfers into a pinned DRAM pool.
Because PCIe links are full-duplex, inbound GDS reads from SSDs to the GPU and outbound D2H writes to host DRAM traverse opposite directions without interfering with each other.
Because host DRAM capacity is limited, \sys manages cached checkpoints under a standard LRU replacement policy: storing checkpoints in compressed form retains $\sim 1.48\times$ more models in memory than raw checkpoints.

\PP{Fast wakeup via layer pipelining}
Reusing the dual-plane reconstruction pipeline over pinned-DRAM shrinks weight loading from multi-second SSD transfers to sub-second H2D transfers, making prefill computation a substantial fraction of wakeup TTFT.
While layer-wise pipelining~\cite{bai2020pipeswitch,yu2025torpor,zhou2026janus} can hide this prefill latency, split-plane compression requires running GPU decompression and bit-merge kernels for later layers concurrently with early-layer prefill on the same GPU: if prefill kernels delay $C$ decompression, the small $C$ staging buffer fills up and stalls PCIe H2D DMA.

\sys resolves this tension via \emph{priority-decoupled stream co-scheduling}.
Compute-free H2D transfers of $R$ and $C$ run on a dedicated DMA copy stream, while GPU decompression and bit-merge kernels execute on a high-priority CUDA restore stream and weight-ready layers run on a normal-priority inference stream gated by lightweight readiness barriers.
Because each transformer layer comprises short, fine-grained kernels, the high-priority restore stream is scheduled ahead of subsequent prefill kernels to free buffer slots promptly and keep PCIe H2D DMA efficient.

\PP{Multi-GPU NVLink aggregation}
\sys seamlessly supports multi-GPU bandwidth aggregation thanks to its mutually independent checkpoint slices.
When idle sibling GPUs are available on the server (selected by the \emph{Model Loading Scheduler}, \autoref{s:design-sched}), each GPU pulls disjoint compressed slices over its own PCIe link, reconstructs them locally, and gathers the restored weights onto the target GPU over NVLink.

\subsection{Cross-Server RDMA Fetching}
\label{s:design-rdma}

\begin{figure}[!t]
\centering
\includegraphics[width=\columnwidth]{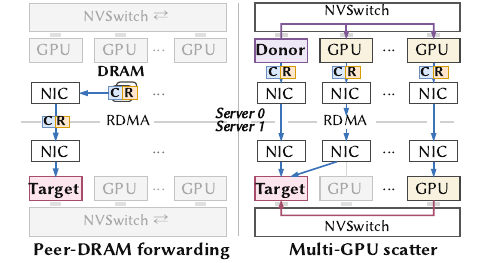}
\caption{Cross-server RDMA fetching paths.}
\label{fig:design-rdma}
\end{figure}

When a target server misses in its local DRAM cache while an RDMA-connected peer server holds the checkpoint in its DRAM cache or idle GPU HBM, \sys fetches weights from the peer server via GPUDirect RDMA (GDR).
On the receiver side, \sys reuses the local reconstruction pipeline and multi-GPU NVLink aggregation, pulling disjoint compressed slices into compact pre-registered HBM buffers across available GPUs.

On the sender side, because GPU HBM holds uncompressed weights, sending from HBM requires online rANS compression and would contend for compute, HBM, and NVLink bandwidth if the peer GPU is actively serving requests~\cite{zhang2025blitzscale}.
Therefore, when the checkpoint is cached only in peer DRAM or when the peer GPU replica is busy (\eg, during scale-out), \sys forwards pre-compressed $[C \mid R]$ slices directly from the peer server's pinned DRAM cache across RNICs (\hyperref[fig:design-rdma]{Figure~\ref*{fig:design-rdma}(a)}), avoiding online compression overhead without interference.

However, reading from host DRAM across multiple RNICs can bottleneck on the CPU host-bridge PCIe bandwidth on multi-NIC servers.
Thus, when an idle replica resides in peer GPU HBM alongside idle sibling GPUs with local RNICs, the donor GPU scatters raw slices over NVLink so participating sender GPUs split, rANS-compress, and stream $(C, R)$ in parallel via GDR (\hyperref[fig:design-rdma]{Figure~\ref*{fig:design-rdma}(b)}), bypassing the host bridge to saturate aggregate RNIC bandwidth.

\section{Fast Model Switcher}
\label{s:design-switch}

Serverless LLM platforms need to serve multiple models concurrently across a shared GPU cluster, requiring an active GPU to switch models once a running instance finishes its requests or exhausts its time quota while another model awaits execution.
Prior systems accelerate model switching by retaining prewarmed runtimes over elastic GPU Virtual Memory Management (VMM)~\cite{nvidia-vmm} pools~\cite{yu2025torpor,lou2026warmserve,yu2026prism,zhou2026janus} to avoid runtime re-initialization and memory reallocation, yet still wait for the outgoing model's in-flight requests to finish before loading the incoming model's weights into HBM.
To break this limitation, \sys overlaps incoming weight transfers with the outgoing model's remaining execution by opportunistically preloading compressed weight slices.

\begin{figure}[!t]
\centering
\includegraphics[width=\columnwidth]{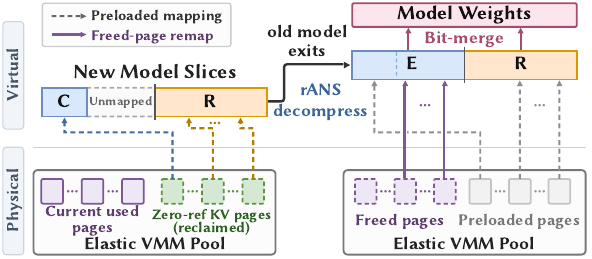}
\caption{Opportunistic weight preloading during model switching.}
\label{fig:design-switch}
\end{figure}

\PP{Opportunistic weight preloading}
When a GPU enters the model-switching state, the request router stops dispatching new requests while the instance executes its in-flight requests to completion.
Because multiple logical KV cache blocks share each $2\,$MiB VMM physical page, \sys tracks per-page active-block reference counts so that both initially unused KV pages and pages whose count drops to zero as requests finish can be repurposed to preload incoming weights.
Meanwhile, since decoding requests may still append KV blocks, \sys first packs new blocks into partially occupied pages, then draws from a small reserved pool of free pages once those fill up, and finally falls back to reclaiming preloaded pages if the reserve is exhausted (details in \autoref{s:impl}).

To preload as much of the incoming checkpoint as possible into limited reclaimed KV space, \sys partially maps each virtual weight slice in compressed $[C \mid R]$ form (\autoref{fig:design-switch}, left).
Specifically, within the incoming model's virtual weight buffer, \sys maps reclaimed physical pages only to the leading region of the lower half for compact $C$ and to the upper half for unchanged $R$, leaving the gap between them unmapped to load more checkpoint slices into the available pages.
Once ongoing requests complete (\autoref{fig:design-switch}, right), \sys reclaims the outgoing model's pages to map the unbacked gaps: because hundreds of preloaded slices already reside in the target weight buffer, \sys decompresses each slice's $C \rightarrow E$ into the lower half via on-chip shared memory to avoid overwriting unread blocks and invokes \autoref{alg:bitmerge} to reconstruct all $[E \mid R]$ slices concurrently in place without extra scratch HBM, while loading remaining slices via the \emph{Multi-Tier Weight Loader}.

\PP{Decoupling static I/O buffers from elastic VMM pools}
GPUDirect transfers over GDS and GDR require explicit memory registration, whereas unmapping and remapping VMM pages across model switches invalidates pinned address translations and forces costly re-registration~\cite{yan2025phoenix}.
\sys eliminates this overhead by maintaining a persistent worker per GPU and carving out dedicated static I/O buffers outside the elastic VMM pool, pinning and registering them once at worker initialization.
Significantly, because \sys's dual-plane pipeline needs minimal staging footprints, these static I/O buffers occupy a negligible memory footprint per GPU (\eg, $128\,$MiB, $<0.2\%$ of total GPU HBM), leaving KV cache capacity virtually intact.

\section{Model Loading Scheduler}
\label{s:design-sched}

While \autoref{s:design-ssd} and \autoref{s:design-switch} accelerate weight loading onto a given idle or switching GPU, serving multiple models across a serverless cluster further requires coordinating \emph{when} instances are launched or reclaimed, \emph{which} target GPUs to activate, and \emph{which} loading path to execute.

\PP{Quota-aware FIFO scheduling}
In a serverless cluster with GPU set $G$ serving multiple models, each active instance is governed by a serving time quota and an idle timeout: an instance returns to the idle GPU pool $G_{\text{idle}}$ when its idle timeout expires, whereas a busy instance that serves past its time quota enters the preemptible pool $G_{\text{pre}}$ and continues serving normally when no reclamation is needed.
Once an instance in $G_{\text{pre}}$ is preempted for a new model, the router stops dispatching new requests to it, and the instance exits after completing its in-flight requests.

When an inference request arrives for model $M$ (requiring $n_M \ge 1$ GPUs to deploy), the request router forwards it directly if active instances of $M$ have spare capacity.
Otherwise, when no instance of $M$ is running (scale-from-zero) or all active instances are saturated (scale-out), the router enqueues an instance-launch task for $M$ into a global first-in-first-out (FIFO) queue.
Whenever a feasible $n_M$-GPU target group can be formed from $G_{\text{idle}} \cup G_{\text{pre}}$, the scheduler pops the head-of-line task, selects the target group $V^\star$ and loading path $\pi^\star$, and marks all participating GPUs as busy.

\PP{Target GPU candidate pruning}
To avoid interference with online serving and weight transfers, \sys tracks a binary idle flag $a_g \in \{0, 1\}$ for each GPU $g$, strictly excluding any busy GPU ($a_g = 0$) from assisting in weight transfer.
Additionally, each $n_M$-GPU candidate group $V$ must reside within a single server to keep intra-instance communication over NVLink.
Whenever at least one server holds $n_M$ idle GPUs, only pure-idle candidate groups ($V \subseteq G_{\text{idle}}$) are considered to avoid evicting warm instances and triggering cascading cold starts. Otherwise, on servers with at least $n_M$ GPUs in $G_{\text{idle}} \cup G_{\text{pre}}$, each candidate group $V$ takes all local idle GPUs first and fills the remaining slots from $G_{\text{pre}}$.

When $V^\star$ contains preemptible GPUs across multi-GPU instances, each preempted instance exits as a whole, and any of its GPUs not included in $V^\star$ return to $G_{\text{idle}}$.
Meanwhile, idle GPUs in $V^\star$ begin loading their shards immediately alongside opportunistic preloading on the preempted GPUs until all $n_M$ GPUs are ready.

\PP{Analytical latency model and path selection}
Given a launch task for model $M$ with compressed checkpoint size $W_c$, for each $n_M$-GPU candidate group $V$, let $\Pi(V)$ denote its candidate weight-loading paths, and let $c_{V,\pi} \in \{0, 1\}$ indicate whether $M$'s checkpoint is resident at the source of path $\pi$.
The scheduler uses binary decision variables $z_{V,\pi} \in \{0, 1\}$ to select a single valid target-path pair:
\[
\sum_{V} \sum_{\pi \in \Pi(V)} z_{V,\pi} = 1, \qquad z_{V,\pi} \le c_{V,\pi}.
\]

Because GPU decompression is orders of magnitude faster than link I/O and can be largely overlapped within \sys's loading pipelines, transfer latency is governed by the effective link bandwidth $B(V, \pi)$.
With multi-GPU aggregation, the idle flags $a_g$ gate same-server sibling GPUs ($g \notin X$) on both the sender group $U$ and target group $V$:
\[
\begin{aligned}
B(V, \pi) &=
\left\{\begin{array}{@{}l@{\;\;}l@{}}
B_{\text{ssd}}, & \text{SSD}, \\
B_{\text{pcie}}(V), & \text{DRAM}, \\
\min\!\big(B_{\text{rdma}}(U),\, B_{\text{rdma}}(V)\big), & \text{RDMA},
\end{array}\right. \\
B_{r}(X) &= \textstyle\sum_{x \in X} b_{r,x} + \sum_{g \notin X} a_g b_{r,g}, \; r \in \{\text{pcie}, \text{rdma}\},
\end{aligned}
\]
where $b_{r,g}$ is GPU $g$'s profiled PCIe or RDMA rate (for peer-DRAM forwarding without a donor GPU group, $B_{\text{rdma}}(U)$ reduces to the peer server's profiled DRAM-to-RDMA rate).

For each candidate group $V$, let $\tau_v \ge 0$ denote the estimated remaining execution time of in-flight requests on GPU $v \in V$ (details in \autoref{s:impl}, $\tau_v = 0$ if $v \in G_{\text{idle}}$), so $V$ finishes its in-flight requests at $\tau_V = \max_{v \in V} \tau_v$.
During the switching window $[0, \tau_V]$, \sys preloads compressed weights $w_{V,\pi}$ up to $V$'s reclaimable KV headroom $H_V = \sum_{v \in V} H_v$, after which the remaining compressed volume transfers in time $t_{V,\pi}$:
\[
\begin{aligned}
w_{V,\pi} &= \min\!\big(H_V,\, B(V, \pi)\,\tau_V,\, W_c\big)\, z_{V,\pi}, \\
t_{V,\pi} &= \frac{W_c\, z_{V,\pi} - w_{V,\pi}}{B(V, \pi)}.
\end{aligned}
\]
Combining the in-flight completion wait and remaining transfer time yields the optimization objective:
\begin{equation}
\label{eq:sched-opt}
\min\; \sum_{V} \sum_{\pi \in \Pi(V)} \big(\tau_V\, z_{V,\pi} + t_{V,\pi}\big).
\end{equation}
Here $z_{V,\pi}$ forms the decision space of size $\sum_V |\Pi(V)|$.
Because symmetric idle GPUs within each server share identical path latencies, deduplicating equivalent groups keeps the candidate count per server small, so $\sum_V |\Pi(V)|$ grows modestly with cluster size. Even across hundred-server clusters, evaluating all pruned $(V, \pi)$ pairs to select the minimum-latency launch plan takes less than $0.2\,$ms, adding negligible scheduling overhead.

\section{Implementation}
\label{s:impl}

We implement \sys in $\sim 4.8\K$ lines of C++, $\sim 2.4\K$ lines of CUDA, and $\sim 5.1\K$ lines of Python across three components integrated with vLLM~\cite{kwon2023vllm}:
(1)~the \emph{Multi-Tier Weight Loader} and checkpoint compiler built atop DietGPU~\cite{meta-dietgpu}, NVIDIA GPUDirect Storage~\cite{nvidia-gds}, and GPUDirect RDMA~\cite{nvidia-gdr},
(2)~the \emph{Fast Model Switcher} and vLLM worker hooks built on the CUDA Driver VMM API~\cite{nvidia-vmm}, and
(3)~the \emph{Model Loading Scheduler} and \emph{Request Router} implemented as distributed actors on Ray~\cite{moritz2018ray}.

\PP{Split-plane checkpoint partitioning}
The checkpoint compiler linearizes model parameters in execution order into a contiguous byte image ($16\B$-aligned per tensor for \cc{base+offset} binding in vLLM), and cuts it into uniform $32\,$MiB slices striped across local NVMe SSDs.
For BF16 format, each $32\,$MiB slice splits evenly into a $16\,$MiB exponent plane $E$ and a $16\,$MiB residual plane $R$ (with analogous byte-aligned splits for FP32, FP16, and FP8 in \autoref{s:eval-precision}).
Each $16\,$MiB $E$ plane is subdivided into $256$ independent $64\,$KiB blocks for parallel rANS compression, matching the $64\,$KiB shared-memory tile size in \autoref{alg:bitmerge}.
$C$ places a $4\,$KiB-aligned header containing the $256$-entry $(\text{offset}, \text{length})$ block index ahead of the compressed blocks (padded to $4\,$KiB), while $R$ stores the $16\,$MiB residuals unchanged alongside a standalone JSON manifest.

\PP{Page-level KV cache reclamation}
To implement the $2\,$MiB page-level reclamation in \autoref{s:design-switch}, \sys augments vLLM's block allocator with a per-page active-block counter and prioritizes partially occupied pages for token-append allocations during model switching.
In addition, \sys maintains a dynamic available-page reserve in vLLM's free list, atomically removing a zero-count page's constituent blocks from the free list for unmapping only when zero-count pages exceed this reserve.
Specifically, for each in-flight request, \sys estimates its remaining output tokens by subtracting the tokens already generated from the model's rolling P95 historical output length.
Summing the required KV blocks across active requests, subtracting the blocks already available inside partially occupied pages, and rounding up to $2\,$MiB page granularity yields this reserve, which shrinks automatically as requests advance or complete.
If a long request still exhausts this reserve, \sys unmaps the latest preloaded slices' $2\,$MiB pages back into vLLM's KV pool on demand. Since the preloaded incoming model checkpoint is read-only, those slices are simply discarded and re-loaded.

\PP{Parameter profiling and runtime estimation}
At node initialization, \sys queries intra-server PCIe and NVLink topology via NVML~\cite{nvidia-nvml} and the Linux PCI subsystem, and runs a one-time microbenchmark to profile the storage, PCIe, and RDMA transfer rates.
At runtime, for each preemptible instance, the local node agent estimates the remaining execution time of in-flight requests from historical output-length statistics, tokens already generated, and rolling inter-token latency as in previous work~\cite{fu2024serverlessllm}.
Because autoregressive output lengths are uncertain, if in-flight requests finish earlier or later than estimated, opportunistic preloading simply stops at actual request completion and leaves any remaining slices to the subsequent loading phase.

\PP{AI-Assisted Implementation}
We used Codex and Claude Code to help the implementation, and manually reviewed all the generated code for readability and correctness.
\section{Evaluation}
\label{s:eval}

\begin{table}[!t]
\centering
\caption{Summary of the 34 evaluated LLMs.}
\label{tab:eval-models}
\small
\setlength{\tabcolsep}{4.5pt}
\begin{tabular}{@{}lccc@{}}
\toprule
\textbf{} & \textbf{Small (TP=1)} & \textbf{Medium (TP=2)} & \textbf{Large (TP=4)} \\
\midrule
Model size & 7B--14B & 24B--35B & 49B--74B \\
\#LLMs     & 14      & 10       & 10       \\
\bottomrule
\end{tabular}
\end{table}

\subsection{Experimental Setup}
\label{s:eval-setup}

\PP{Testbed}
We conduct our experiments on a five-node cluster, each node equipped with 8 NVIDIA H100 GPUs ($80\,$GiB HBM per GPU) interconnected via NVSwitch.
Each node has two Intel Xeon Platinum 8457C CPUs, $1\TB$ of DDR5 DRAM, PCIe Gen5$\times$16 GPU host interfaces, and four $3.84\TB$ NVMe SSDs. Among these servers, two are interconnected via RDMA and equipped with eight 400Gbps network interface cards, while the remaining machines are connected to one another through a 100Gbps Ethernet network.

\PP{Baselines}
We compare \sys against four baselines:
\squishlist
\item \textbf{vLLM}~\cite{kwon2023vllm}: stores checkpoints in Safetensors~\cite{safetensors} format on local SSDs and supports DRAM sleep/wake-up mode to offload and reload model weights.
\item \textbf{ServerlessLLM (SLLM)}~\cite{fu2024serverlessllm}: converts checkpoints into a loading-optimized format to pipeline local storage/DRAM reads with locality-aware node placement.
\item \textbf{BlitzScale}~\cite{zhang2025blitzscale}: accelerates cross-server scale-out by transferring weights from peer GPUs over multi-NIC RDMA with multi-GPU aggregation and zig-zag layer-wise execution scheduling.
\item \textbf{Prism}~\cite{yu2026prism}: pools GPU memory via elastic VMM ballooning and aggregates multi-GPU PCIe bandwidth over NVLink during weight loading.
\squishend
To isolate performance gains from serving-engine differences, \sys and all serverless baselines are built atop the same vLLM~\cite{kwon2023vllm} engine with prewarmed worker pools and offline KV-cache and CUDA Graph materialization~\cite{zeng2025medusa}.
At the cluster level, all systems share the same quota-aware FIFO scheduling to prevent long-tail model starvation while preserving each baseline's native placement and path-selection policy (\eg, SLLM's DRAM-locality routing and BlitzScale's peer-RDMA selection).
Orthogonal serving features (\eg, live request migration in SLLM and intra-GPU spatial sharing in Prism) can be combined with \sys.

\PP{Models and workloads}
We deploy a heterogeneous pool of 34 popular open-source native BF16 models spanning diverse model architectures, organized into three categories by tensor-parallel (TP) degree, as summarized in \autoref{tab:eval-models} (full model list in \hyperref[s:supp-models]{Supplementary Material~\ref*{s:supp-models}}).
The pool totals 2.30\,TB of raw checkpoints (1.56\,TB after compression). Across all baselines, we allocate 512\,GB of pinned host DRAM per server as the weight cache while storing all checkpoints on each server's local NVMe SSDs. We drive these models using two production LLM serving traces, ServeGen~\cite{xiang2026servegen} and Chatbot Arena~\cite{zheng2023judging,chiang2024chatbot}, mapping their real traces onto our three model categories to naturally preserve production popularity skew, arrival burstiness, and prompt length distributions (details in \hyperref[app:workloads]{Supplementary Material~\ref*{app:workloads}}).
Meanwhile, following prior work~\cite{li2023alpaserve,duan2024muxserve,yu2026prism}, we vary request load by scaling request counts by a factor while preserving the original traffic patterns to simulate various scenarios.

\PP{Metrics}
Our primary end-to-end performance metrics are time-to-first-token (TTFT) and time-per-output-token (TPOT) SLO attainment.
To establish SLOs for each model, we first run its workload on dedicated GPUs to measure its P95 TTFT and TPOT latencies (producing base TTFT SLOs of $17$--$324\,$ms and TPOT SLOs of $4.4$--$35.5\,$ms), and then scale these base values by a factor to evaluate performance under varying latency requirements, following prior work~\cite{li2023alpaserve,lou2026hydraserve,yu2026prism}.
We also report total throughput across the cluster, as well as cold-start latency, measured from the end of cluster scheduling to the generation of the first token for a newly launched instance.

\begin{figure*}[!t]
\centering
\includegraphics[width=\textwidth]{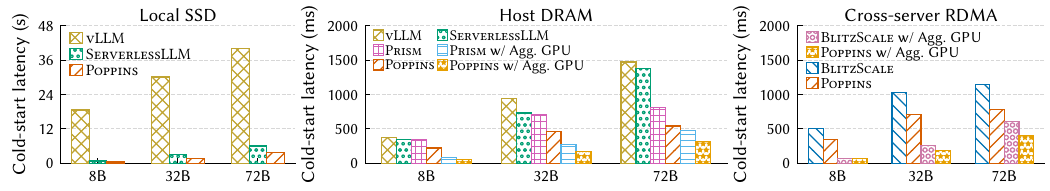}
\caption{Cold-start latency across three model sizes on (a)~local SSDs, (b)~host DRAM with and without multi-GPU bandwidth aggregation, and (c)~cross-server RDMA with and without multi-GPU bandwidth aggregation.}
\label{fig:eval-coldstart}
\end{figure*}

\subsection{Cold-Start Latency}
\label{s:eval-coldstart}
\label{s:eval-ssd}

We first evaluate the model cold-start latency across the three weight-loading tiers on three representative model sizes.
On each tier, we compare \sys against the baselines that have optimized the corresponding data path.

\PP{Local SSD}
\hyperref[fig:eval-coldstart]{Figure~\ref*{fig:eval-coldstart}(a)} reports cold-start latency from the local NVMe SSDs, where \sys achieves $10.9\times$--$42.7\times$ speedups over vLLM and $1.63\times$--$1.80\times$ over ServerlessLLM.
vLLM performs poorly because Safetensors loads weights tensor-by-tensor via on-demand page mapping, incurring frequent OS page faults and unpinned host-memory copies that leave multi-SSD bandwidth severely underutilized.
ServerlessLLM avoids these overheads with multi-threaded direct I/O over contiguous partitions, but remains limited by reading full uncompressed checkpoints and staging them through host DRAM.
\sys overcomes both bottlenecks by cutting storage I/O transfer bytes via split-plane compression and transferring data directly from SSDs to GPUs via GPUDirect Storage, while its dual-plane pipeline hides decompression and bit-merging behind storage I/O.
Consequently, \sys sustains $41\GBs$ of effective weight-loading bandwidth, exceeding the 28 GB/s theoretical storage I/O limit.

\PP{Host DRAM}
\hyperref[fig:eval-coldstart]{Figure~\ref*{fig:eval-coldstart}(b)} reports cold-start latency from pinned host DRAM, where \sys achieves $2.14\times$, $1.89\times$, and $1.52\times$ speedups on average over vLLM, ServerlessLLM, and Prism, respectively.
vLLM is slowest because its sleep/wake-up path remaps GPU virtual memory pages on the critical path and copies weights tensor-by-tensor.
ServerlessLLM and Prism eliminate fragmented copies by transferring large contiguous chunks from pinned DRAM into pre-allocated GPU buffers (with ServerlessLLM incurring additional cross-process store coordination and shared host-memory bandwidth contention at larger TP degrees). However, both systems remain fundamentally bounded by transferring full uncompressed weights over PCIe and waiting for the entire checkpoint to arrive before prefill.

In contrast, \sys reduces data transfer volume via lossless compression and overlaps early-layer prefill via priority-decoupled stream co-scheduling (\autoref{s:design-dram-path}).
We further compare \sys against Prism with multi-GPU bandwidth aggregation: by loading compressed slices across 8 GPUs, \sys accelerates its non-aggregated counterpart by $2.76\times$ and outperforms Prism by $1.53\times$ on average.

\PP{Cross-server RDMA}
\hyperref[fig:eval-coldstart]{Figure~\ref*{fig:eval-coldstart}(c)} reports cross-server cold-start latency over RDMA when fetching weights from a peer server, where \sys achieves a $1.45\times$ speedup on average over BlitzScale.
With multi-GPU bandwidth aggregation across all RNICs and GPUs, \sys further accelerates non-aggregated \sys by $3.73\times$ and outperforms BlitzScale by $1.33\times$ on average. This performance improvement is attributed to lossless compression.

\PP{Summary across loading tiers}
In our server architecture, host DRAM achieves the lowest latency thanks to higher PCIe bandwidth, closely followed by cross-server RDMA, whereas local SSD is an order of magnitude slower due to storage I/O bandwidth limits.
Accordingly, the three paths play complementary roles in cluster serving.
Host DRAM serves warm reactivations at minimum latency when a model is cached locally, while cross-server RDMA absorbs local DRAM misses from peer servers to form a shared cluster-wide cache pool.
Meanwhile, local SSD acts as a capacity-unlimited fallback for cluster-wide cold misses.
These distinct trade-offs motivate our scheduler to dynamically select the fastest loading path based on real-time checkpoint cache residency, GPU runtime status, and available link bandwidth.

\subsection{End-to-End Experiments}
\label{s:eval-trace}
\begin{figure*}[!t]
\centering
\includegraphics[width=\textwidth]{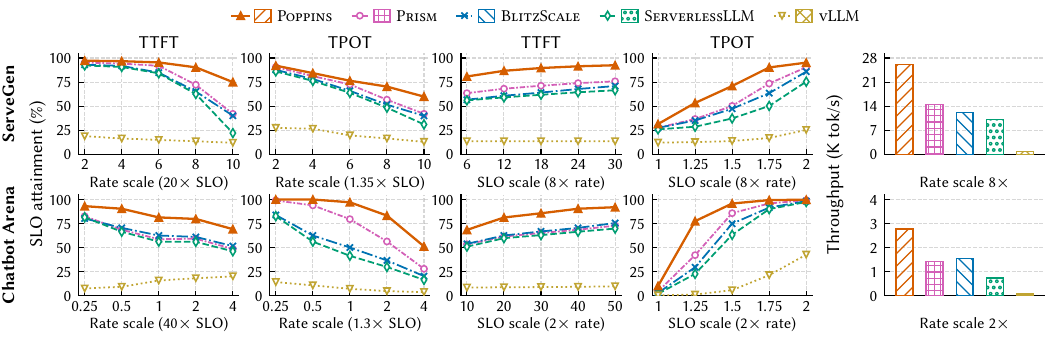}
\caption{End-to-end serving of 34 LLMs on 40 H100 GPUs across ServeGen (top) and Chatbot Arena (bottom): TTFT and TPOT SLO attainment vs.\ request rate scale and SLO scale, plus total cluster throughput (right).}
\label{fig:eval-trace}
\end{figure*}

We next evaluate the complete \sys system across all five servers under production traces (\autoref{fig:eval-trace}).

\PP{Varying request rate scales}
In the left two columns of \autoref{fig:eval-trace}, ServeGen exhibits strong popularity skew and bursty arrivals, concentrating traffic onto a shifting hot subset of models. \sys sustains $>90\%$ TTFT attainment up to $8\times$ load, supporting $1.29\times$--$1.90\times$ higher request rates than serverless baselines, because lossless compression retains $1.48\times$ more models per node in host DRAM. At the same time, fast multi-GPU PCIe/RDMA loading prevents cascading cache evictions and head-of-line launch queueing.

In contrast, Chatbot Arena invokes nearly all 34 models every minute, whose combined footprint ($74$ GPUs) exceeds our $40$-GPU cluster and forces continuous model switching even at low load.
This shift flips baseline rankings: Prism outperforms BlitzScale on locality-rich ServeGen via local PCIe aggregation, whereas BlitzScale edges out Prism on Chatbot Arena by reducing single-node DRAM misses over RDMA between the two RDMA servers. 
\sys improves TTFT SLO attainment by $1.13\times$--$1.50\times$ over serverless baselines on Chatbot Arena by unifying compressed multi-node caching, model preloading, and the faster GDS SSD path.
For TPOT, slow baseline cold starts stall arriving requests into oversized decode batches once instances become ready, whereas \sys improves TPOT SLO attainment by $1.25\times$ and $1.82\times$ on average over serverless baselines on ServeGen and Chatbot Arena through faster instance readiness.

\PP{Varying SLO scales}
In the middle two columns, tight TTFT budgets ($6\times$--$12\times$ on ServeGen and $10\times$--$20\times$ on Chatbot Arena) admit mainly active instances and sub-second local-DRAM reactivations.
As TTFT budgets relax, \sys's compressed RDMA transfers and pipelined GDS loads also fall within budget.
Consequently, \sys reaches $92.5\%$ TTFT attainment on ServeGen and $92.0\%$ on Chatbot Arena, whereas all baselines stay below $76\%$ even at the most relaxed SLOs.
Meanwhile, TPOT attainment rises sharply past $1.25\times$ SLO across serverless systems (exceeding $90\%$ at $1.75\times$ in \sys) because weight loading is isolated from the active decoding phase, whereas vLLM plateaus much lower due to Safetensors cold-start timeouts.

\PP{Total cluster throughput}
In the rightmost column, shrinking weight-loading and switching stalls converts otherwise idle GPU time into token generation, enabling \sys to achieve $26.1\K\,$tok/s on ServeGen ($2.18\times$ on average over serverless baselines and $30.4\times$ over vLLM).
Because continuous model churn on Chatbot Arena consumes a much larger fraction of cluster GPU time in weight transitions, \sys's throughput advantage expands further to $2.51\times$ on average over serverless baselines ($2.77\K\,$tok/s, $34.6\times$ over vLLM).

\subsection{Deep Dive into \sys}
\label{s:eval-ablation}
\label{s:eval-precision}
\label{s:eval-breakdown}

\begin{figure}[!t]
\centering
\includegraphics[width=\columnwidth]{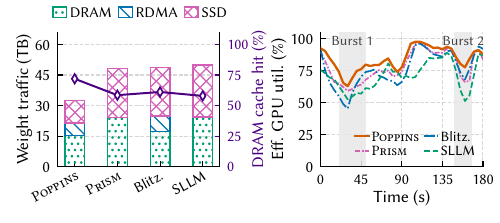}
\caption{(a)~Weight traffic per tier and DRAM cache hit rate; (b)~effective GPU utilization across a $180\,$s time window.}
\label{fig:eval-cluster-tiers}
\end{figure}

\begin{figure}[!t]
\centering
\includegraphics[width=\columnwidth]{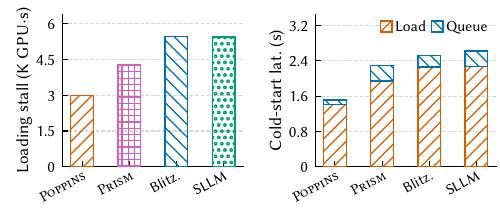}
\caption{(a)~GPU stall time; (b)~cold-start latency breakdown.}
\label{fig:eval-cluster-stalls}
\end{figure}

\begin{figure}[!t]
\centering
\includegraphics[width=\columnwidth]{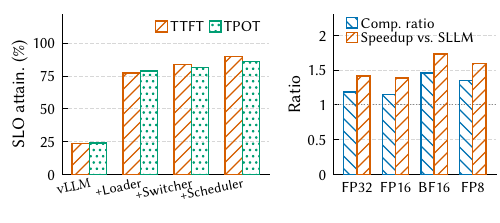}
\caption{(a)~Step-by-step component ablation on ServeGen ($8\times$ rate scale, $10\times$ TTFT and $1.5\times$ TPOT SLOs), and (b)~compression ratio and cold-start speedup over ServerlessLLM across floating-point formats.}
\label{fig:eval-breakdown}
\end{figure}

\PP{Cluster-level resource efficiency analysis}
To uncover where \sys's end-to-end gains originate at the cluster level, we examine cross-tier weight traffic, cache residency, runtime GPU utilization, and GPU loading stalls on the ServeGen workload.
On the memory hierarchy (\hyperref[fig:eval-cluster-tiers]{Figure~\ref*{fig:eval-cluster-tiers}(a)}), \sys enhances the cluster DRAM cache hit rate to $71.9\%$ while cutting total weight traffic by $1.51\times$ and slow SSD reads by $2.24\times$ on average over serverless baselines, excluding background D2H cache writes over idle outbound PCIe.
Notably, this SSD traffic reduction substantially exceeds the $1.48\times$ compression ratio due to a compounding cache effect: lossless compression packs more checkpoints into each server's DRAM cache and pools cached weights across the RDMA-connected servers at the cluster level.

This cache-retention effect directly improves runtime GPU utilization (\hyperref[fig:eval-cluster-tiers]{Figure~\ref*{fig:eval-cluster-tiers}(b)}): during \emph{Burst~1}, uncached long-tail arrivals force SSD loads across all systems, but \sys recovers $\sim 30\,$s faster thanks to faster compressed SSD loading. When \emph{Burst~2} requests earlier models again, baselines suffer another sharp drop because uncompressed weights have already evicted those models from DRAM, whereas \sys serves reactivations directly from compressed host DRAM to return to high GPU utilization quickly.

Lower model cold-start latency further shrinks GPU loading stalls by $1.69\times$ on average over serverless baselines (\hyperref[fig:eval-cluster-stalls]{Figure~\ref*{fig:eval-cluster-stalls}(a)}) and reduces FIFO launch-queue wait by $3.20\times$ on average (\hyperref[fig:eval-cluster-stalls]{Figure~\ref*{fig:eval-cluster-stalls}(b)}).
Queueing delay drops even more sharply than loading time because slow uncompressed loads occupy target GPUs longer and block subsequent launches in the FIFO queue, whereas \sys frees GPUs much faster via compressed loading and overlapped preloading.
Together, faster per-launch transfers, $2.24\times$ lower slow SSD traffic from higher cache residency, and $3.20\times$ shorter FIFO queue waiting compound across the cluster, explaining how a $1.48\times$ compression ratio amplifies into up to $3.79\times$ higher end-to-end throughput (\autoref{s:eval-trace}).

\PP{Component breakdown}
We next break down \sys under the same setting (\hyperref[fig:eval-breakdown]{Figure~\ref*{fig:eval-breakdown}(a)}).
Adding the \emph{Multi-Tier Weight Loader} (\autoref{s:design-ssd}) improves TTFT and TPOT attainment by $3.31\times$ and $3.27\times$ over vLLM by eliminating I/O bottlenecks and expanding DRAM cache capacity.
The \emph{Fast Model Switcher} (\autoref{s:design-switch}) brings a further $1.09\times$ and $1.04\times$ improvement by preloading compressed weights into reclaimed zero-reference KV pages during model switching, hiding partial weight transfer latency.
Finally, the \emph{Model Loading Scheduler} (\autoref{s:design-sched}) adds another $1.07\times$ and $1.06\times$ gain by selecting the optimal target GPUs and loading path across the cluster.

\begin{table}[!t]
\centering
\caption{Storage I/O path performance breakdown on loading the 14B model.}
\label{tab:eval-gds-ablation}
\small
\setlength{\tabcolsep}{3.6pt}
\begin{tabular}{@{}lccc@{}}
\toprule
\textbf{Storage Loading Design} & \textbf{Time} & \textbf{Eff.\ BW} & \textbf{vs.\ Raw} \\
\midrule
Unaligned GDS                  & $3.43\,$s & $8.62\GBs$  & $0.31\times$ \\
Unsplit rANS + GDS             & $2.25\,$s & $13.14\GBs$ & $0.47\times$ \\
Split-plane w/o dual-plane     & $1.89\,$s & $15.61\GBs$ & $0.56\times$ \\
Page-aligned Raw GDS           & $1.06\,$s & $27.93\GBs$ & $1.00\times$ \\
\textbf{\sys} & $\mathbf{0.73\,}$\textbf{s} & $\mathbf{40.62}\GBs$ & $\mathbf{1.45\times}$ \\
\bottomrule
\end{tabular}
\end{table}

\PP{Storage I/O path performance breakdown}
To verify why compression and GDS cannot simply be combined naively, \autoref{tab:eval-gds-ablation} compares \sys against four GDS baselines on the 14B model.
Reading unaligned tensor offsets degrades GDS to $8.62\GBs$, whereas page-aligned Raw GDS sustains $27.93\GBs$ near the $28\GBs$ hardware limit.
Applying rANS without bit-plane splitting drops effective bandwidth to $13.14\GBs$ ($2.13\times$ slower than Raw GDS) by routing all weight bytes through decompression, and even split-plane compression without our dual-plane pipeline reaches only $15.61\GBs$ ($1.79\times$ slower than Raw GDS) because sharing staging slots between asymmetric $C$ and $R$ planes stalls GDS reads.
By combining page-aligned plane separation, the dual-plane pipeline, and zero-buffer in-place reconstruction, \sys reaches $40.62\GBs$, outperforming the Page-aligned Raw GDS by $1.45\times$.

\PP{Multi-precision compatibility}
\sys can also be adapted to other weight formats beyond BF16.
Following previous work~\cite{meta-dietgpu, ma2026ucclzip}, \sys splits each format into byte-aligned compressible ($E$) and residual ($R$) planes:
BF16 and FP32 extract the $8$-bit exponent into $E$ ($1\B$) and leave the remaining bits in $R$ ($1\B$ or $3\B$);
FP16 splits each $2\B$ value at its byte boundary, placing the upper byte (sign, $5$-bit exponent, and $2$ fraction bits) in $E$ and the lower byte in $R$; and
FP8 pairs two values to pack four exponent bits from each into $E$ ($1\B$) and the remaining bits into $R$ ($1\B$).
\hyperref[fig:eval-breakdown]{Figure~\ref*{fig:eval-breakdown}(b)} reports the resulting compression ratios and cold-start speedups over ServerlessLLM across all four formats from storage.
Across all four formats, \sys achieves a $1.29\times$ compression ratio and a $1.53\times$ cold-start speedup over ServerlessLLM on average, demonstrating that lossless compression generalizes cleanly across various weight formats.

\begin{figure}[!t]
\centering
\includegraphics[width=\columnwidth]{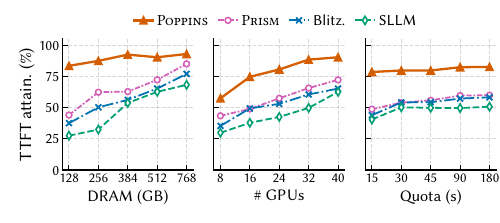}
\caption{Sensitivity of TTFT SLO attainment to per-server DRAM cache capacity, cluster GPU count, and serving time quota.}
\label{fig:eval-sensitivity}
\end{figure}

\PP{Parameter sensitivity}
\autoref{fig:eval-sensitivity} evaluates \sys across varying host-DRAM cache capacities, cluster GPU counts, and serving time quotas.
As per-server DRAM shrinks from $768\GB$ down to $128\GB$, baseline attainment drops sharply to $27.5\%$--$44.0\%$ due to frequent cache evictions, whereas \sys retains $83.4\%$ attainment (up to $3.03\times$ over baselines) by caching more compressed checkpoints in DRAM and the fast GDS SSD path.
As the cluster scales from $8$ to $40$ GPUs, \sys consistently outperforms all baselines across every scale: on a single server without RDMA, it already leads via compressed DRAM caching and fast local PCIe/GDS loading, and as more servers join, it further benefits from cross-server compressed RDMA pooling and coordinated multi-tier scheduling.
Finally, shortening the time quota from $180\,$s to $15\,$s on Chatbot Arena triggers more frequent model switching and degrades baseline attainment to $40.4\%$--$48.7\%$, whereas \sys sustains $78.5\%$--$82.6\%$ across all quotas (up to $1.94\times$ over baselines at $15\,$s) through fast compressed loading and model preloading.

\section{Related Work}
\label{s:relwk}

\PP{Serverless cold-start optimization}
Prior serverless systems reduce container and runtime startup via sandbox caching, snapshot restore, and OS-level GPU checkpointing~\cite{oakes2018sock,du2020catalyzer,wang2021faasnet,wei2025phoenixos}, while LLM startup optimizations prewarm workers~\cite{hong2024optimus,lou2026warmserve}, materialize KV budgets and CUDA Graphs offline~\cite{zeng2025medusa}, compute KV capacity analytically~\cite{lou2026hydraserve}, or reuse compiled artifacts during in-process graph capture~\cite{kim2026cairn}.
Once control-plane initialization is removed, physical weight loading dominates startup latency.
To accelerate weight loading, ServerlessLLM~\cite{fu2024serverlessllm} pipelines chunked reads across SSDs, pinned host DRAM, and GPUs over loading-optimized tensor partitions, Prism~\cite{yu2026prism} aggregates sibling-GPU PCIe bandwidth over NVLink, BlitzScale~\cite{zhang2025blitzscale} and FaaScale~\cite{yu2026faascale} stream or multicast weights across servers with overlapped execution, HydraServe~\cite{lou2026hydraserve} temporarily partitions models across pipeline-parallel nodes to parallelize pulls from bandwidth-limited cloud object storage before consolidating KV caches, and Phoenix~\cite{yan2025phoenix} reduces GDS buffer-registration overhead.
However, all these systems transfer uncompressed weights and remain bounded by storage, PCIe, and network bandwidths, while \sys complements control-plane prewarming by introducing split-plane lossless compression.

\PP{Multi-model LLM serving}
Multi-model serving platforms multiplex shared GPU clusters across diverse models through predictable scheduling and model-parallel co-location~\cite{gujarati2020clockwork,zhang2023shepherd,li2023alpaserve}, spatial-temporal slicing and offloading~\cite{duan2024muxserve,gao2025weaver}, or adapter and model-family sharing~\cite{chen2024punica,sheng2024slora,wu2024dlora,zhang2026mfs}.
To time-share GPUs across distinct models, PipeSwitch~\cite{bai2020pipeswitch} and Torpor~\cite{yu2025torpor} pipeline weight swapping from host DRAM, Aegaeon~\cite{xiang2025aegaeon} multiplexes host-DRAM-resident models via token-level preemption and KV cache swapping under prefill--decode disaggregation, Prism~\cite{yu2026prism} reclaims memory across weights and KV caches via GPU VMM ballooning, and Janus~\cite{zhou2026janus} employs dual-timescale scheduling on a customized inference engine mainly for Ascend NPUs~\cite{Ascend}.
However, these systems still transfer uncompressed checkpoints when loading or switching heterogeneous base models, whereas \sys accelerates model switching and multi-tier loading with split-plane lossless compression.

\PP{Lossless compression in LLM inference}
Recent works exploit the low exponent entropy of floating-point tensors for bit-exact LLM inference.
For model weights, NeuZip~\cite{hao2024neuzip}, DFloat11~\cite{zhang2025dfloat11}, and ECF8~\cite{yang2026ecf8} decode entropy-coded exponents on GPU SMs, Tan \etal~\cite{tan2026shannon} approach the Shannon entropy bound across weight formats via tile-level ANS decoding in GEMM shared memory, ZipServ~\cite{fan2026zipserv} fuses fixed-length exponent decoding into Tensor Core registers, ZipFloat~\cite{wang2026zipfloat} combines exponent sparsification with bit-matrix packing, and Huff-LLM~\cite{yubeaton2025huffllm} designs custom Huffman hardware.
Beyond HBM-resident weights, lossless compression has also been explored for KV cache transfers and attention~\cite{kamath2026ibp,guo2026splitzip,zhu2026loomkv,chen2026zipfusion}, CPU checkpoint storage~\cite{ning2024fmdelta,hershcovitch2025zipnn,waddington2025snapshots,bravo2026neuralzip}, general GPU codecs~\cite{meta-dietgpu,nvidia-nvcomp-de}, and collective communication~\cite{ma2026ucclzip}.

\section{Conclusion}
\label{s:conclusion}

This paper introduces \sys, a serverless LLM serving system that accelerates model cold starts while maximizing SLO attainment via lossless compression.
\sys achieves this by introducing a split-plane checkpoint format for fast multi-tier weight loading and combining fast model switching with cluster scheduling for optimal instance deployment.

{
\footnotesize
\setlength{\bibsep}{3pt}
\bibliographystyle{abbrvnat}
\bibliography{conf,p}
}

\twocolumn[%
  \begin{center}
    {\normalfont\bfseries\fontsize{16pt}{19pt}\selectfont Supplementary Material\par}
    \vskip 1.0em
  \end{center}%
]

\setcounter{section}{0}
\setcounter{figure}{0}
\setcounter{table}{0}
\renewcommand{\thesection}{S\arabic{section}}
\renewcommand{\thesubsection}{\thesection.\arabic{subsection}}
\renewcommand{\thesubsubsection}{\thesubsection.\arabic{subsubsection}}
\renewcommand{\thefigure}{S\arabic{figure}}
\renewcommand{\thetable}{S\arabic{table}}
\renewcommand{\theHsection}{S\arabic{section}}
\renewcommand{\theHsubsection}{\theHsection.\arabic{subsection}}
\renewcommand{\theHsubsubsection}{\theHsubsection.\arabic{subsubsection}}
\renewcommand{\theHfigure}{S\arabic{figure}}
\renewcommand{\theHtable}{S\arabic{table}}

\section{Evaluated Model Pool}
\label{s:supp-models}

\autoref{tab:supp-models} lists all 34 open-source native BF16 models evaluated in our multi-model serving experiments (\autoref{s:eval-setup}), spanning dense Transformer, hybrid linear-attention, and Mixture-of-Experts (MoE) architectures across three tensor-parallel (TP) categories.
Within each category, the pool includes both general-purpose foundation/instruction-tuned models and domain-specialized fine-tuned or distilled variants (coding, reasoning, and mathematics), with every model stored as an independent physical checkpoint on each node's local NVMe SSDs.

\begin{table}[H]
\centering
\caption{Complete list of the 34 open-source native BF16 LLMs across the three tensor-parallel categories.}
\label{tab:supp-models}
\footnotesize
\renewcommand{\arraystretch}{1.18}
\setlength{\tabcolsep}{4pt}
\begin{tabular}{@{}l >{\raggedright\arraybackslash}p{5.9cm}@{}}
\toprule
\textbf{Category} & \textbf{Evaluated Models (BF16)} \\
\midrule
\textbf{Small} &
\emph{Foundation/Inst (8):} Gemma-4-12B, Qwen3.5-9B, Ministral-3-14B-2512, Qwen3-8B, Qwen3-14B, Qwen2.5-7B-Inst, Qwen2.5-14B-Inst, Llama-3.1-8B-Inst.\\
(7B--14B, $\text{TP}=1$) &
\emph{FT/Distill (6):} Qwen2.5-Coder-14B, Qwen2.5-Math-7B, DS-R1-Distill-Qwen-14B, DS-R1-Distill-Llama-8B, Hermes-3-Llama-8B, Tulu-3-8B. \\
\midrule
\textbf{Medium} &
\emph{Foundation/Inst (5):} Qwen3.5-27B, Qwen3.5-35B-A3B, Qwen3-30B-A3B, Gemma-4-31B, Qwen3-32B.\\
(24B--35B, $\text{TP}=2$) &
\emph{FT/Distill (5):} QwQ-32B, DS-R1-Distill-Qwen-32B, Qwen2.5-Coder-32B, OpenThinker-32B, Devstral-Small-2-24B. \\
\midrule
\textbf{Large} &
\emph{Foundation/Inst (5):} Nemotron-3.5-Bolt-74B-A9B, Llama-3.1-70B-Inst, Llama-3.3-70B-Inst, Qwen2.5-72B-Inst, Nemotron-Super-49B-v1.5.\\
(49B--74B, $\text{TP}=4$) &
\emph{FT/Distill (5):} DS-R1-Distill-Llama-70B, Hermes-4-70B, Tulu-3-70B-SFT, OpenMath2-70B, Llama-3.1-Nemotron-70B. \\
\bottomrule
\end{tabular}
\end{table}

\section{Workload Construction}
\label{app:workloads}

To evaluate multi-model serving under production traffic dynamics, we construct two deterministic multi-model production traces from ServeGen~\cite{xiang2026servegen} and Chatbot Arena~\cite{zheng2023judging,chiang2024chatbot} across our 34-model pool (\autoref{tab:trace-stats}).
Both traces preserve the original arrival burstiness, idle intervals, and input/output token-length distributions, recording each request's arrival timestamp, target model, prompt length, and output length.

\PP{ServeGen}
ServeGen~\cite{xiang2026servegen} characterizes production LLM serving workloads on Alibaba Cloud Model Studio, organizing anonymized client streams into small (\cc{m-small}), medium (\cc{m-mid}), and large (\cc{m-large}) model pools.
We sample 14, 10, and 10 disjoint active client streams from \cc{m-small}, \cc{m-mid}, and \cc{m-large}, mapping them one-to-one onto our Small ($\text{TP}=1$), Medium ($\text{TP}=2$), and Large ($\text{TP}=4$) categories, respectively.
Within each category, higher-volume streams are assigned to foundation/instruction models and lower-volume streams to fine-tuned or distilled variants, after which all 34 per-model streams are merged chronologically.

\PP{Chatbot Arena}
Chatbot Arena~\cite{zheng2023judging,chiang2024chatbot} contains $33\K$ timestamped user conversations across 20 LLMs, where each battle dispatches a user prompt to two models concurrently.
We order all battles by timestamp and unpack each into two concurrent model requests.
For multi-turn conversations, prior turns are concatenated into the prompt context and the final assistant response defines the target output length, tokenizing with the Llama-3.1 BPE tokenizer and discarding empty responses or sequences exceeding the $4{,}096$-token context limit.
To map the 20 original model streams onto our 34-model pool without smoothing out session-level burstiness or idle gaps, we keep the 6 lowest-volume long-tail models unchanged and partition each of the top 14 models into two disjoint streams via deterministic hashing on the anonymized user ID, producing 34 streams ($14 \times 2 + 6 = 34$).
Finally, we rank the 34 streams by request volume and distribute them round-robin across the Small, Medium, and Large categories---again pairing higher-traffic streams with foundation models and lower-traffic streams with specialized variants---so that every TP category spans both popular and long-tail workloads.

\begin{table}[H]
\centering
\caption{Summary statistics of the multi-model production traces ($1\times$ base request scale). \emph{Active/min} counts distinct active models per 1-minute window, and \emph{Idle} and \emph{Med.\ CV} report the median per-model idle gap ($\ge 5\,$s) and inter-arrival coefficient of variation.}
\label{tab:trace-stats}
\footnotesize
\renewcommand{\arraystretch}{1.18}
\setlength{\tabcolsep}{3.5pt}
\begin{tabular}{@{}l c c c c c@{}}
\toprule
\textbf{Trace} & \textbf{QPS} & \textbf{Active/min} & \textbf{Idle} & \textbf{Med.} & \textbf{In / Out} \\
& \textbf{(Avg/Peak)} & \textbf{(Avg/Peak)} & \textbf{(s)} & \textbf{CV} & \textbf{(Mean tok)} \\
\midrule
\textbf{ServeGen}      & 6.0 / 31.0 & 22.3 / 29 & 17.8 & 1.51 & 387 / 162 \\
\textbf{Chatbot Arena} & 6.2 / 60.0 & 30.9 / 34 & 9.9  & 1.60 & 89 / 174 \\
\bottomrule
\end{tabular}
\end{table}

\end{document}